\pdfoutput=1

\documentclass[twocolumn,epjc3]{svjour3} 
\journalname{Eur. Phys. J. C}

\RequirePackage{comment}

\def\makeheadbox{{
\hbox to0pt{\vbox{\baselineskip=10dd\hrule\hbox
to\hsize{\vrule\kern3pt\vbox{\kern3pt
\hbox{}
\hbox{}
\kern3pt}\hfil\kern3pt\vrule}\hrule}
\hss}}}

\usepackage{amsmath}
\usepackage{amssymb}
\usepackage{graphicx}
\usepackage{lmodern}
\usepackage{makecell}
\usepackage{multirow}
\usepackage{tikz}

\usepackage{listings}
\usepackage{float}
\newfloat{mycode}{tbph}{lol}
\floatname{mycode}{Listing}

\usepackage[colorlinks=true, citecolor=blue, linkcolor=blue, urlcolor=blue, pdfborder={0 0 0}, breaklinks=true]{hyperref} 

\usepackage[switch,columnwise]{lineno}

\newcommand*\patchAmsMathEnvironmentForLineno[1]{
  \expandafter\let\csname old#1\expandafter\endcsname\csname #1\endcsname
  \expandafter\let\csname oldend#1\expandafter\endcsname\csname end#1\endcsname
  \renewenvironment{#1}
     {\linenomath\csname old#1\endcsname}
     {\csname oldend#1\endcsname\endlinenomath}}
\newcommand*\patchBothAmsMathEnvironmentsForLineno[1]{
  \patchAmsMathEnvironmentForLineno{#1}
  \patchAmsMathEnvironmentForLineno{#1*}}
\AtBeginDocument{
\patchBothAmsMathEnvironmentsForLineno{equation}
\patchBothAmsMathEnvironmentsForLineno{align}
\patchBothAmsMathEnvironmentsForLineno{flalign}
\patchBothAmsMathEnvironmentsForLineno{alignat}
\patchBothAmsMathEnvironmentsForLineno{gather}
\patchBothAmsMathEnvironmentsForLineno{multline}
}

\begin{document}

\newcommand{\mgamc}{MadGraph}
\newcommand{\as}{$\alpha_{s}$}
\newcommand{\eemumu}{\mbox{$e^+\!e^-\!\!\rightarrow\!\mu^+\!\mu^-$}}
\newcommand{\ggtt}{\mbox{$gg\!\rightarrow\! t\bar{t}$}}
\newcommand{\ggttg}{\mbox{$gg\!\rightarrow\! t\bar{t}g$}}
\newcommand{\ggttgg}{\mbox{$gg\!\rightarrow\! t\bar{t}gg$}}
\newcommand{\ggttggg}{\mbox{$gg\!\rightarrow\! t\bar{t}ggg$}}
\newcommand{\ggttgggg}{\mbox{$gg\!\rightarrow\! t\bar{t}gggg$}}
\newcommand{\ggttggggg}{\mbox{$gg\!\rightarrow\! t\bar{t}ggggg$}}
\newcommand{\twotosix}{\mbox{$2\!\rightarrow\!6$}}
\newcommand{\twotoseven}{\mbox{$2\!\rightarrow\!7$}}
\newcommand{\sk}{{\tt sigmaKin}}


\newcommand{\figrddm}[1]{
\begin{figure*}[#1]
\centering
\hspace*{-0.03\textwidth}
\includegraphics[width=1.06\textwidth,clip]{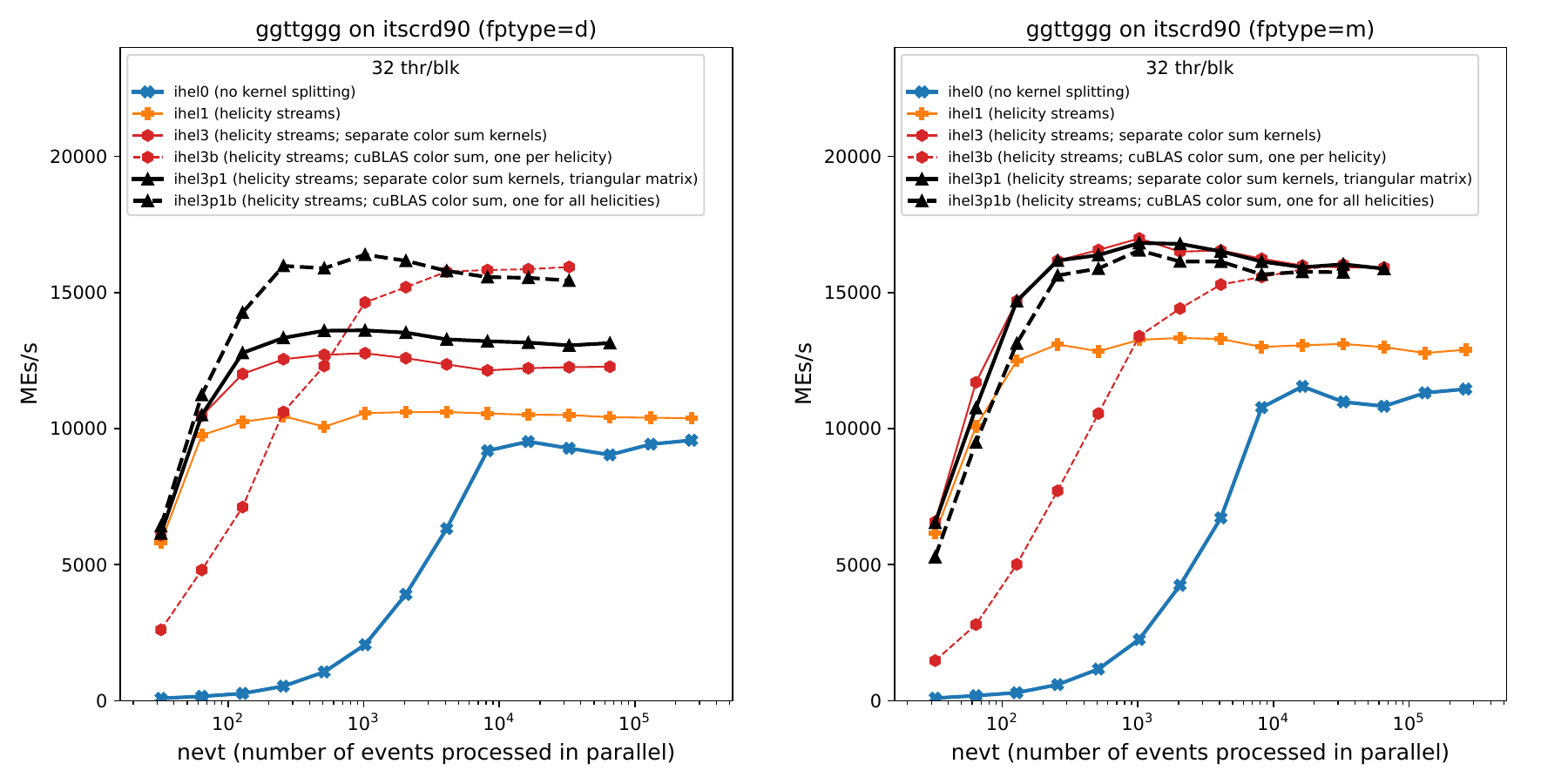}\\
\caption{
Throughputs (ME/s) 
as a function of the number 
of events {\tt nevt}
processed in parallel
in one GPU iteration,
for an NVIDIA V100 GPU
at CERN,
on a node equipped
with Intel
Xeon Silver 4216 CPUs.
Code built 
using CUDA 12.0 and {\tt gcc} 11.5.
Higher is better.
The 2 plots correspond 
to the \ggttggg\ physics process in two 
floating point 
precisions
(double and mixed).
For GPU kernels,
{\tt nevt} is equal to
the GPU grid size
(total number of threads
in the grid);
this is varied by 
changing the number of blocks,
while the number 
of threads per block
is fixed to 32 
(NVIDIA GPU warp size). 
Each plot compares
different scenarios
considered in this paper:
(ihel0)  
release v1.00.02,
before kernel splitting;
(ihel1) helicity streams;
(ihel3) color sum kernel;
(ihel3b) cuBLAS color sum;
(ihel3p1) 
release v1.01.01,
color sum kernel;
(ihel3p1b) 
release v1.01.01,
cuBLAS color sum.
The notation ``ihelN'' refers 
to successive steps 
in kernel splitting 
developments
(see Fig.~1 in
Ref.~\cite{bib:arxivAV}
for more details).
Results for cuBLAS
were obtained
using the
default configuration
of the library,
with TF32 math mode
disabled.
Adapted from Fig.~4 in
Ref.~\cite{bib:arxivAV}.
}
\label{fig:rd90dm}
\end{figure*}
}


\newcommand{\figcspctblas}[1]{
\begin{figure*}[#1]
\centering
\hspace*{-0.02\textwidth}
\includegraphics[width=0.96\textwidth,clip]{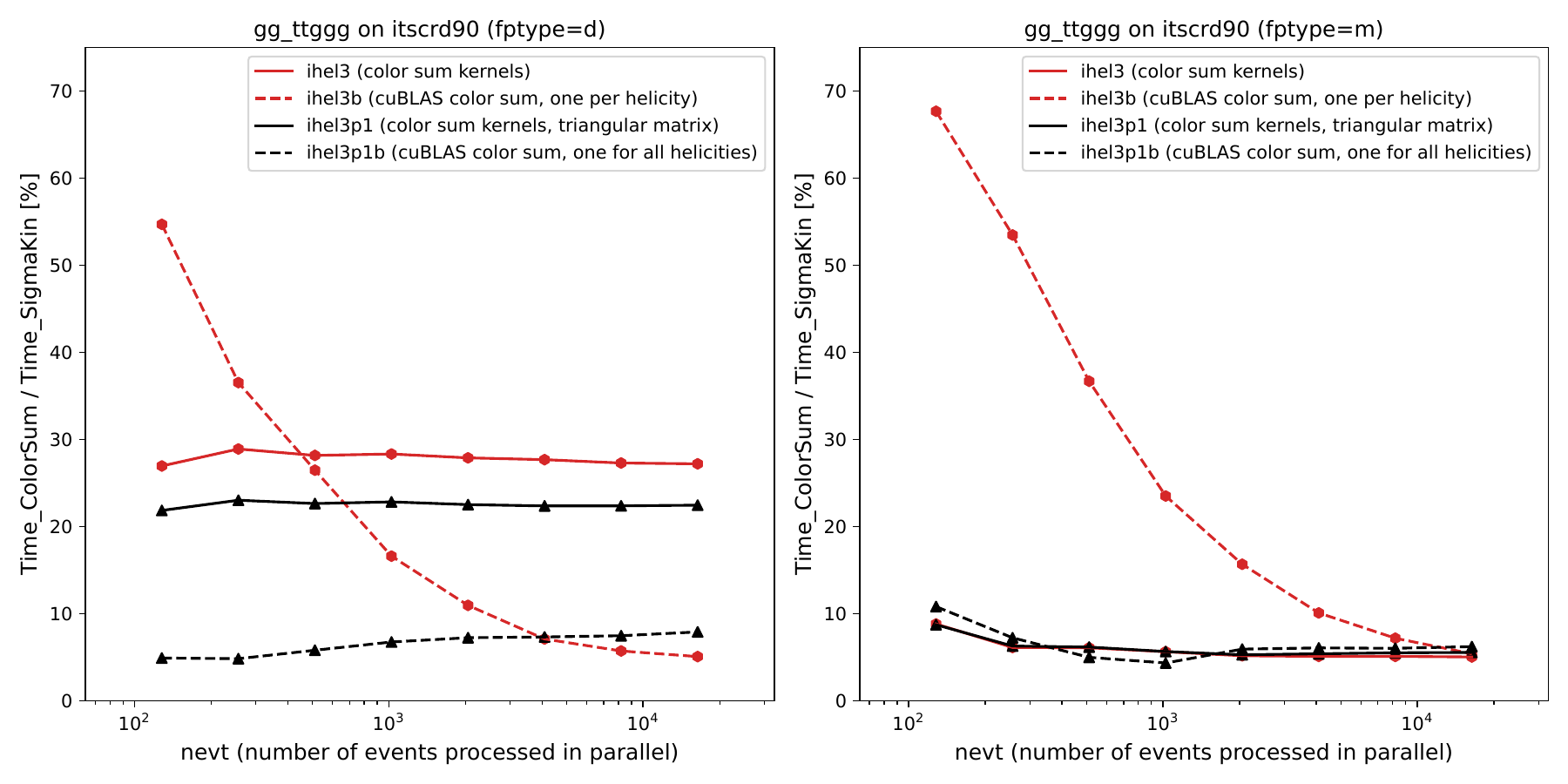}
\vspace*{-0.1cm}
\caption{
Time spent 
in the color sum
as a fraction 
of the total time
spent in the \sk\ ME engine
for the \ggttggg\ process,
as a function of the number 
of events {\tt nevt}
processed in parallel
in one GPU iteration.
Lower is better.
In each plot,
four curves are shown,
using the ihel3 (red) 
and ihel3p1 (black)
codebases,
in the CUDA kernel (solid)
and cuBLAS (dashed)
implementations.
The two plots
correspond 
to two
floating point precisions
(double and mixed).
The handling of the
{\tt nGoodHel} good helicities
is different 
in the various scenarios.
In the two CUDA kernel
implementations,
{\tt nGoodHel} kernels 
are launched in separate
helicity streams,
each 
on a GPU grid
of size {\tt nevt}:
in particular,
{\tt nevt} is the product 
of the number of threads per block, 
which is fixed to 32,
by the varying number 
of blocks in the GPU grid.
For the cuBLAS implementations:
in ihel3b, {\tt nGoodHel} 
separate cuBLAS color matrix 
multiplications are computed
for different helicity streams,
using dual amplitude vectors
with {\tt nevt} events;
in ihel3p1b, 
a single set of
cuBLAS color matrix 
multiplications 
is computed
for all helicities,
in the default stream,
using dual amplitude vectors
with {\tt nGoodHel*nevt} events.
Measurements performed
with an NVIDIA V100 GPU
(using CUDA 12.0 and {\tt gcc} 11.5),
on the same node
as in
Fig.~\ref{fig:rd90dm}.
Results for cuBLAS
were obtained
using the
default configuration
of the library,
with TF32 math mode
disabled.
Adapted from Fig.~8 in
Ref.~\cite{bib:arxivAV}.
}
\label{fig:cspctblas}
\end{figure*}
}


\newcommand{\figdpgscan}[1]{
\begin{figure*}[#1]
\centering
\hspace*{-0.01\textwidth}
\includegraphics[width=1.00\textwidth,clip]{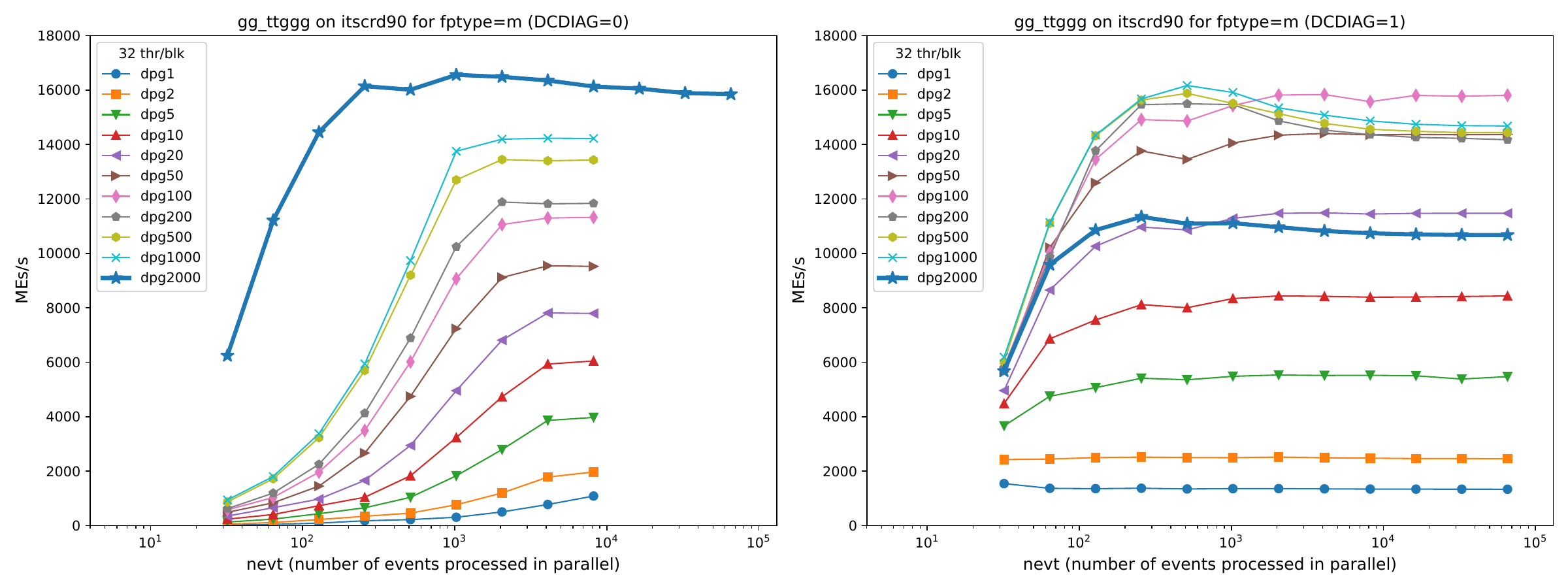}\\
\caption{
Throughputs (ME/s) 
as a function of the number 
of events {\tt nevt}
processed in parallel
in one GPU iteration,
for \ggttggg\ on 
an NVIDIA V100 GPU
(using CUDA 12.0 and {\tt gcc} 11.5).
Higher is better.
For GPU kernels,
{\tt nevt} is equal to
the GPU grid size
(total number of threads
in the grid);
this is varied by 
changing the number of blocks,
while the number 
of threads per block
is fixed to 32 
(NVIDIA GPU warp size). %
Each plot compares
code generated 
with different numbers
of diagrams per group
({\tt dpg}),
ranging from 1 to 2000.
The thick solid line
({\tt dpg2000}) corresponds
to the case where
all 1240 diagrams
are in a single diagram group,
i.e. to the default 
scenario for \ggttggg\ elsewhere in 
this paper.
The 2 plots correspond 
to code built
in the {\tt DCDIAG=0}
(left: each diagram
group is a kernel)
and {\tt DCDIAG=1}
(right: there is a single 
kernel, calling all diagram
groups as device functions)
build modes.
The QCD color sum
involves a
120 x 120 color matrix
and is computed
using CUDA kernels.
The calculation
involves 128 helicity
streams.
Adapted from Fig.~12 in
Ref.~\cite{bib:arxivAV}.
}
\label{fig:dpgscan}
\end{figure*}
}


\newcommand{\tabggttfourggpu}[1]{
\begin{table*}[#1]
\hspace*{-0.5cm}
\centering
\begin{tabular}{|l|c|c|c|c|c|c|c|c|c|}
\hline
\multicolumn{10}{|c|}{\ggttgggg\ with 
15495 diagram groups 
(1 {\tt dpg}, 100 {\tt dpf})}\\
\hline
\multirow{2}{*}{Build mode} & 
\multirow{2}{*}{Build time} & 
\multicolumn{8}{c|}
{Throughputs in MEs/s 
(blocks * threads)}\\
\cline{3-10}
&& 1*32 & 2*32 & 4*32 & 8*32 &
16*32 & 32*32 & 64*32 & 128*32 \\
\hline
{\tt DCDIAG=0} & 48m & 
3.2E-2 & 6.4E-2 & 1.3E-1 & 2.4E-1 & 
4.0E-1 & fail & fail & fail \\
{\tt DCDIAG=1} & 10m & 
6.5E-1 & 1.2E0 & 2.1E0 & 3.1E0 & 
4.2E0 & 4.9E0 & 5.4E0 & 5.7E0 \\
\hline
\multicolumn{10}{c}{}\\
\hline
\multicolumn{10}{|c|}{\ggttgggg\ with 
1550 diagram groups 
(10 {\tt dpg}, 100 {\tt dpf})}\\
\hline
\multirow{2}{*}{Build mode} & 
\multirow{2}{*}{Build time} & 
\multicolumn{8}{c|}
{Throughputs in MEs/s 
(blocks * threads)}\\
\cline{3-10}
&& 1*32 & 2*32 & 4*32 & 8*32 &
16*32 & 32*32 & 64*32 & 128*32 \\
\hline
{\tt DCDIAG=0} & 4m30s & 
6.6E-1 & 1.4E0 & 2.6E0 & 3.2E0 & 
4.8E0 & fail & fail & fail \\
{\tt DCDIAG=1} & 3m50s & 
1.7E1 & 2.8E1 & 4.2E1 & 4.7E1 & 
5.1E1 & 5.1E1 & 5.2E1 & 5.2E1 \\
\hline
\multicolumn{10}{c}{}\\
\hline
\multicolumn{10}{|c|}{\ggttgggg\ with 
155 diagram groups 
(100 {\tt dpg}, 100 {\tt dpf})}\\
\hline
\multirow{2}{*}{Build mode} & 
\multirow{2}{*}{Build time} & 
\multicolumn{8}{c|}
{Throughputs in MEs/s 
(blocks * threads)}\\
\cline{3-10}
&& 1*32 & 2*32 & 4*32 & 8*32 &
16*32 & 32*32 & 64*32 & 128*32 \\
\hline
{\tt DCDIAG=0} & 8m50s & 
2.9E0 & 5.9E0 & 1.1E1 & 2.1E1 & 
4.0E1 & fail & fail & fail \\
{\tt DCDIAG=1} & 6m20s & 
7.0E1 & 1.1E2 & 1.7E2 & 2.1E2 & 
2.4E2 & 2.4E2 & 2.4E2 & 2.4E2 \\
\hline
\multicolumn{10}{c}{}\\
\hline
\multicolumn{10}{|c|}{\ggttgggg\ with 
78 diagram groups 
(200 {\tt dpg}, 200 {\tt dpf})}\\
\hline
\multirow{2}{*}{Build mode} & 
\multirow{2}{*}{Build time} & 
\multicolumn{8}{c|}
{Throughputs in MEs/s 
(blocks * threads)}\\
\cline{3-10}
&& 1*32 & 2*32 & 4*32 & 8*32 &
16*32 & 32*32 & 64*32 & 128*32 \\
\hline
{\tt DCDIAG=0} & 15m & 
4.1E0 & 9.3E0 & 1.8E1 & 3.5E1 & 
6.6E1 & fail & fail & fail \\
{\tt DCDIAG=1} & 17m & 
fail & fail & fail & fail & 
fail & fail & fail & fail \\
\hline
\multicolumn{10}{c}{}\\
\hline
\multicolumn{10}{|c|}{\ggttgggg\ with 
16 diagram groups 
(1000 {\tt dpg}, 1000 {\tt dpf})}\\
\hline
\multirow{2}{*}{Build mode} & 
\multirow{2}{*}{Build time} & 
\multicolumn{8}{c|}
{Throughputs in MEs/s 
(blocks * threads)}\\
\cline{3-10}
&& 1*32 & 2*32 & 4*32 & 8*32 &
16*32 & 32*32 & 64*32 & 128*32 \\
\hline
{\tt DCDIAG=0} & 2h57m & 
6.5E0 & 1.2E1 & 2.4E1 & 4.7E1 & 
8.9E1 & fail & fail & fail \\
{\tt DCDIAG=1} & 
failed (killed by 
{\tt oom-kill}) &
N/A & N/A & N/A & N/A & 
N/A & N/A & N/A & N/A \\ 
\hline
\end{tabular}
\vspace*{1mm}
\caption{
CUDA run time performance
of \ggttgggg\ in
different {\tt DCDIAG} modes
and with different
numbers of diagrams per group
({\tt FPTYPE=m}).
Results for an NVIDIA A100 GPU 
(using CUDA 12.4 and {\tt gcc} 11.5).
The tests are executed
with a special 
configuration
to bypass 
helicity filtering,
which is 
performed sequentially 
one helicity at a time
and would slow down 
tests 
without any real gain:
for \ggttgggg\ (and
all other processes
in this paper),
in fact,
all helicities contribute
to the ME calculation.
As a basic validation 
of physics results,
it was only checked 
that all calculations
return exactly 
the same average ME value,
when starting from the
same random number seeds,
for all {\tt DCDIAG} and
diagram-per-group modes.
The calculations
process 15495
Feynman diagrams
using 256 helicity
streams.
The QCD color sum
involves a
720 x 720 color matrix
and is computed
using CUDA kernels:
as shown in Table~8
of~Ref.~\cite{bib:arxivAV},
it should be noted
that a further speedup 
of the color sum
by one order of
magnitude can be
obtained with cuBLAS.
Adapted from Table~6 in
Ref.~\cite{bib:arxivAV}.
}
\label{tab:ggtt4ggpu}
\vspace*{-2.5mm}
\end{table*}
}


\newcommand{\tabggttfourgcpu}[1]{
\begin{table*}[#1]
\hspace*{-0.5cm}
\centering
\begin{tabular}{|l|c|c|c|c|c|}
\hline
\multicolumn{6}{|c|}{\ggttgggg\ with 
15495 diagram groups 
(1 {\tt dpg}, 100 {\tt dpf})
--- build takes 2m20s}\\
\hline
\emph{C++ SIMD build mode} &
{\tt none} & {\tt sse4} & {\tt avx2} & {\tt 512y} & {\tt 512z} \\
\hline
\emph{Time to compute 16 MEs}
\hspace*{1.5cm} &
33.9s & 37.8s & 32.8s & 31.6s & 30.3s \\
\emph{Throughput} & 
0.47/s & 0.42/s & 0.49/s  & 0.51/s & 0.53/s \\
\emph{Speedup w.r.t. none} & 
x1 & x0.90 & x1.03 & x1.07 & x1.12 \\
\hline
\multicolumn{6}{c}{}\\
\hline
\multicolumn{6}{|c|}{\ggttgggg\ with 
1550 diagram groups 
(10 {\tt dpg}, 100 {\tt dpf})
--- build takes 3m10s}\\
\hline
\emph{C++ SIMD build mode} &
{\tt none} & {\tt sse4} & {\tt avx2} & {\tt 512y} & {\tt 512z} \\
\hline
\emph{Time to compute 16 MEs} & 
9.57s & 10.27s & 4.59s & 4.89s & 3.83s \\
\emph{Throughput} & 
1.67/s & 1.56/s & 3.48/s  & 3.27/s & 4.18/s \\
\emph{Speedup w.r.t. none} & 
x1 & x0.93 & x2.08 & x1.96 & x2.50 \\
\hline
\multicolumn{6}{c}{}\\
\hline
\multicolumn{6}{|c|}{\ggttgggg\ with 
155 diagram groups 
(100 {\tt dpg}, 100 {\tt dpf})
--- build takes 3m}\\
\hline
\emph{C++ SIMD build mode} &
{\tt none} & {\tt sse4} & {\tt avx2} & {\tt 512y} & {\tt 512z} \\
\hline
\emph{Time to compute 16 MEs} & 
7.18s & 4.52s & 1.73s & 1.53s & 1.05s \\
\emph{Throughput} & 
2.23/s & 3.53/s & 9.22/s  & 10.0/s & 15.2/s \\
\emph{Speedup w.r.t. none} & 
x1 & x1.59 & x4.14 & x4.69 & x6.83 \\
\hline
\multicolumn{6}{c}{}\\
\hline
\multicolumn{6}{|c|}{\ggttgggg\ with 
78 diagram groups 
(200 {\tt dpg}, 200 {\tt dpf})
--- build takes 3m10s}\\
\hline
\emph{C++ SIMD build mode} &
{\tt none} & {\tt sse4} & {\tt avx2} & {\tt 512y} & {\tt 512z} \\
\hline
\emph{Time to compute 16 MEs} & 
6.30s & 3.46s & 1.45s & 1.40s & 0.89s \\
\emph{Throughput} & 
2.54/s & 4.63/s & 11.0/s  & 11.4/s & 18.0/s \\
\emph{Speedup w.r.t. none} & 
x1 & x1.82 & x4.33 & x4.50 & x7.08 \\
\hline
\multicolumn{6}{c}{}\\
\hline
\multicolumn{6}{|c|}{\ggttgggg\ with 
16 diagram groups 
(1000 {\tt dpg}, 1000 {\tt dpf}) 
--- build takes 3m40s}\\
\hline
\emph{C++ SIMD build mode} &
{\tt none} & {\tt sse4} & {\tt avx2} & {\tt 512y} & {\tt 512z} \\
\hline
\emph{Time to compute 16 MEs} & 
6.23s & 3.08s & 1.29s & 1.22s & 0.72s \\
\emph{Throughput} & 
2.57/s & 5.19/s & 12.4/s  & 13.1/s & 22.2/s \\
\emph{Speedup w.r.t. none} & 
x1 & x2.02 & x4.81 & x5.11 & x8.65 \\
\hline
\multicolumn{6}{c}{}\\
\hline
\multicolumn{6}{|c|}{\ggttgggg\ with 
2 diagram groups 
(10000 {\tt dpg}, 10000 {\tt dpf})
--- build takes 28m}\\
\hline
\emph{C++ SIMD build mode} &
{\tt none} & {\tt sse4} & {\tt avx2} & {\tt 512y} & {\tt 512z} \\
\hline
\emph{Time to compute 16 MEs} & 
6.05s & 2.93s & 1.22s & 1.17s & 0.70s \\
\emph{Throughput} & 
2.64/s & 5.45/s & 13.1/s  & 13.7/s & 22.9/s \\
\emph{Speedup w.r.t. none} & 
x1 & x2.06 & x4.97 & x5.18 & x8.66 \\
\hline
\multicolumn{6}{c}{}\\
\hline
\multicolumn{6}{|c|}{\ggttgggg\ with 
1 diagram group 
(100000 {\tt dpg}, 100000 {\tt dpf}) --- build FAILS}\\
\hline
\multicolumn{6}{|c|}
{{\tt g++: internal compiler error: Segmentation fault}}\\
\multicolumn{6}{|c|}
{{\tt Please submit a full bug report,
with preprocessed source if appropriate}}\\
\hline
\end{tabular}
\vspace*{2.5mm}
\caption{
C++ run time performance
of \ggttgggg\ in
different SIMD modes
and with 
different
numbers of diagrams per group.
Results for a single core
of an Intel Xeon Gold 6326 CPU
(using {\tt gcc} 11.5).
The tests are 
specially configured
to bypass 
helicity filtering, 
which is 
performed
sequentially 
one helicity at a time.
As a basic validation 
of physics results,
it was only checked 
that all calculations
return exactly 
the same average ME value,
when starting from the
same random number seeds,
for all SIMD and
diagram-per-group modes.
The CUDACPP 
SIMD build modes
have been described
in detail
in Refs.~\cite{bib:vchep2021,bib:arxivAV}.
By construction,
\none, \ssef, 
\avxt, \foty\ and 
\fotz\ process 
1, 2, 4, 4 and 8
events per SIMD vector, 
in double precision,
corresponding 
to maximum theoretical
SIMD speedups
x1, x2, x4, x4 and x8.
The results shown
in the table are
for {\tt FPTYPE=m},
where the
Feynman diagram calculation,
which 
represents around 90\%
of the time spent in this 
\ggttgggg\ calculation
(see 
Table~7 of
Ref.~\cite{bib:arxivAV})
is computed in double precision.
The observed SIMD speedups
for \dpg=100 or higher
are therefore close to
the maximum achievable;
for lower values of \dpg,
performance is instead
much lower, both with
and without SIMD vectorization.
Adapted from Table~5 in
Ref.~\cite{bib:arxivAV}.
}
\label{tab:ggtt4gcpu}
\vspace*{-4mm}
\end{table*}
}


\newcommand{\tabggttfiveg}[1]{
\begin{table*}[#1]
\hspace*{-0.5cm}
\centering
\begin{tabular}{|l|c|c|c|c|c|}
\hline
\multicolumn{6}{|c|}{\ggttggggg\ (1000 diagrams per group and per file)
--- build takes 55m}\\
\hline
\emph{C++ SIMD build mode} &
{\tt none} & {\tt sse4} & {\tt avx2} & {\tt 512y} & {\tt 512z} \\
\hline
\emph{Time to compute 16 MEs} & 
472.7s & 
337.3s & 
214.9s & 
176.2s &
179.8s \\
\emph{$\rightarrow$ Time in {\tt calculate\_jamps}} &
397.9s (84.2\%) &
305.6s (90.6\%) &
198.6s (92.4\%) &
160.4s (91.1\%) &
171.2s (95.2\%) \\
\emph{$\rightarrow$ Time in {\tt color\_sum\_cpu}} &
74.8s (15.8\%) &
31.7s (9.4\%) &
16.3s (7.6\%) &
15.7s (8.9\%) &
8.7s (4.8\%) \\
\emph{Throughput} & 
3.38E-2/s & 
4.74E-2/s & 
7.45E-2/s & 
9.08E-2/s & 
8.90E-2/s \\
\emph{Speedup w.r.t. none} & 
x1 & x1.40 & x2.20 & x2.68 & x2.63 \\
\emph{Mean ME value / E-13} & 
1.748038 &
1.748038 &
1.748038 &
1.748038 &
1.748038 \\
\hline
\end{tabular}
\caption{
Run time performance,
including profiling 
of Feynman diagrams
and color sums,
for \ggttggggg\ in 
different SIMD modes
({\tt FPTYPE=m}).
Results for a single core
of an Intel Xeon Gold 6326 CPU
(using {\tt gcc} 11.5).
The tests are 
specially configured
to bypass 
helicity filtering, 
which is 
performed
sequentially 
one helicity at a time.
The average ME value
shown in the table,
computed from the same
random numbers in all cases,
is used as a basic validation 
of physics results.
The calculations
involve 231280
Feynman diagrams,
512 helicity
streams and a
5040 x 5040 color matrix.
Code generation
took 30 hours
and was configured
with 1000 diagrams 
per group and per file.
The size of the
source code 
is 720 MB
for the Feynman
diagram calculation
and 140 MB
for the color sum.
The code was later
instrumented with 
{\tt rdtsc} timers
for color sum profiling.
Adapted from Table~9
in~Ref.~\cite{bib:arxivAV}.
}
\label{tab:ggtt5g}
\end{table*}
}


\newcommand{\tabncu}[1]{
\begin{table*}[#1]
\centering
\begin{tabular}{|l|c|l|c|c|}
\hline
\emph{\makecell{Color sum\\implementation}} & 
\emph{\makecell{Blocks*Threads\\({\tt nevt})}} & 
\emph{Function} & 
\emph{FP64} & 
\emph{\makecell{Tensor\\cores}} \\ 
\hline
Kernel & 8*1 &
{\tt color\_sum\_kernel} &
2.0\% & 0.0\% \\
\hline
Kernel & 512*32 &
{\tt color\_sum\_kernel} &
10.4\% & 0.0\% \\
\hline
\multirow{2}{*}{cuBLAS} & 
\multirow{2}{*}{8*1} &
{\tt cutlass::Kernel2$<$cutlass\_80\_tensorop
\ldots$>$} &
0.6\% & 35.7\% \\
& &
{\tt gemvNSP\_kernel$<$\ldots
cublasGemvTensorStridedBatched\ldots$>$} &
2.3\% & 0.0\% \\
\hline
\multirow{2}{*}{cuBLAS} & 
\multirow{2}{*}{512*32} &
{\tt
sm80\_xmma\_gemm\_f64f64\_\ldots\_tensor8x8x4\_kernel} &
1.2\% & 85.7\% \\
& &
{\tt gemvx::kernel$<$\ldots
cublasGemvTensorStridedBatched\ldots$>$} &
11.4\% & 0.1\% \\
\hline
\end{tabular}
\caption{Summary 
of the results
for the profiling
of the {\tt check.exe} 
application,
using the
NVIDIA NSight Compute 
({\tt ncu}) profiler
version 2024.1.1.0.
The results are obtained
on an NVIDIA A100 GPU
at CERN,
on a node equipped
with AMD EPYC 7313 CPUs,
using double precision 
({\tt FPTYPE=d})
in the ihel3/ihel3b
versions of CUDACPP.
Code built 
using CUDA 12.4 and {\tt gcc} 11.5.
Only the kernels
in one specific
helicity stream
were profiled.
The columns represent 
the following:
(1) color sum implementation
(two configurations are tested:
default using CUDA kernels;
cuBLAS without TF32 math mode);
(2) GPU grid size configuration
for the kernel implementation
(or, equivalently, number of events
processed in one cuBLAS multiplication);
(3) simplified function name
printed out by the profiler;
(4) FP64 (CUDA core) activity,
as per {\tt ncu} metric
{\tt sm\_\_pipe\_fp64\_cycles\_active.avg.pct\_of\_peak\_sustained\_active};
(5) tensor core activity,
as per {\tt ncu} metric 
{\tt sm\_\_pipe\_tensor\_cycles\_active.avg.pct\_of\_peak\_sustained\_active}.
}
\label{tab:ncu}
\vspace*{0mm}
\end{table*}
}


\title{Overview of
GPU kernel splitting developments
in MadGraph}

\author{Andrea Valassi\thanksref{e1,addr1}}
\thankstext{e1}{andrea.valassi@cern.ch}
\institute{CERN, Experimental Physics Department,
CH-1211 Geneva 23, Switzerland\label{addr1}}
\journalname{Eur. Phys. J. C}

\date{
Wednesday 23 December 2026
}

\maketitle

\begin{abstract}
The CUDACPP plugin for the
MadGraph\ event generator,
which accelerates 
matrix element 
calculations for leading-order 
processes
using a data parallel
approach on vector CPUs 
and GPUs, was released 
in October 2024.
In this paper, I 
give a brief overview of
three 
additional 
``kernel splitting''
enhancements
in CUDACPP
that I have 
developed since that time,
namely helicity streams,
BLAS color sums
and Feynman diagram splitting,
pointing out their relevance
for MadGraph and 
possibly
also 
in a more general context.
\end{abstract}

\renewcommand{\topfraction}{.9}
\renewcommand{\floatpagefraction}{.9}

\section{Introduction}

The MadGraph5\_aMC@NLO~\cite{bib:mg5,bib:mg5amc}
physics event generator
(in the following, 
MadGraph for simplicity)
is an essential component 
of the data processing 
and analysis workflows
of many high-energy physics 
(HEP) experiments, 
notably those at CERN's 
Large Hadron Collider (LHC).
Event generation 
in the LHC experiments has
a large computational cost,
which is predicted 
to further increase
during the High-Luminosity
LHC (HL-LHC) 
programme~\cite{bib:csbs}.
This has motivated many
efforts aimed at modernising
and accelerating 
event generator software.
In this context,
a recent advance
has been the 
optimization
of the \mgamc\ event generator 
using~a data parallel approach
on graphics 
processing units (GPUs)
and on CPUs with 
SIMD (Single Instruction Multiple Data) 
vector instructions. 
The main focus 
of the project
has been the calculation
on these architectures
of the matrix element (ME) for each event,
as this is the computational bottleneck
of the 
\mgamc\ workflow 
for complex physics processes.
This is achieved
through a new code-generating 
``CUDACPP'' plugin of \mgamc,
which allows the calculation
of MEs 
for leading-order (LO) 
processes
using 
vectorized C++ on SIMD CPUs,
or using CUDA and HIP 
on NVIDIA and AMD GPUs, respectively.

The five-year journey 
to the first production 
release of CUDACPP 
in October 2024
has been extensively documented~\cite{bib:vchep2021,bib:ichep2022,bib:acat2022,bib:chep2023,bib:chep2024,bib:zw2025}
by the team behind that effort.
In this paper,
I give a brief overview of 
three additional enhancements
of CUDACPP 
that I developed after the 
initial release of the 
plugin.
This is a concise version
of a more detailed report
available on arXiv~\cite{bib:arxivAV},
which 
also contains a review of
some design and implementation choices 
in the CUDACPP 
architecture,
and 
the description of 
a few other 
tests and 
enhancements.
A common feature 
of the three new developments 
I cover in this paper
is that they can 
be described
as ``kernel splitting'' enhancements, 
as they all imply complementary ways
to split into smaller components
the large monolithic kernel 
(a single function
in a single source 
code file)
that was previously used by CUDACPP
for the ME calculation.
All these enhancements 
mainly targeted 
the CUDA implementation for NVIDIA GPUs,
but the large code refactoring 
that they imply was also propagated 
to the vectorized C++ code for CPUs
and to the HIP code for AMD GPUs.
Their performance 
was tested for 
different physics processes,
software configurations
and hardware architectures.

The overall 
architecture of CUDACPP
and the software
development process
used in the work
on kernel splitting
are described in
detail in 
Ref.~\cite{bib:arxivAV}.
However,
two important points
are 
worth mentioning here.
First,
the work
described in this paper
only concerns 
the CUDA/HIP/C++ codebase
rather than 
the Fortran one,
and could therefore
be developed using 
``standalone''
CUDACPP applications,
not integrated 
with the MadEvent
phase space sampling
infrastructure
of LO \mgamc.
Second,
all code changes 
were initially
developed using 
the code specifically
generated for some
selected physics processes,
and only later were
backported to the
CUDACPP code-generating
plugin:
one essential point
in this context 
was that the
git repository of the
{\tt madgraph4gpu}
project~\cite{bib:mg4gpu-github},
unlike
that of the 
overall \mgamc\ project~\cite{bib:mg5amc-github},
contains not only 
the code-generating 
infrastructure but also 
the code-generated software 
for several physics processes.
This 
second point
has also been
a key ingredient
of some unrelated
recent developments~\cite{bib:mvf}
using CUDACPP
for 
next-to-leading-order (NLO)
calculations.

The outline of this paper is the following.
Helicity streams,
which reduce by two orders
of magnitude the minimum number of events
that must be processed 
on a GPU to use it efficiently,
are described in Sec.~\ref{sec:helstr}.
The implementation
of QCD color sums using BLAS on GPUs,
which accelerates 
this part
of the calculation 
for complex physics processes
and allows the potential exploitation
of NVIDIA GPU Tensor Cores,
is described in Sec.~\ref{sec:cublas}.
Feynman diagram splitting,
which enables the calculation
of complex physics processes
that were previously incomputable
with CUDACPP,
notably \ggttgggg\ on GPUs
and \ggttggggg\ on CPUs
(which involve over 15k
and 230k Feynman
diagrams, respectively)
is described 
in Sec.~\ref{sec:fdsplit}.
In each case,
I describe the issues, results
and technical solutions,
pointing out the relevance
of this work
for MadGraph and 
in a more general context.
Finally, I give some
conclusions in Sec.~\ref{sec:concl}.

\figrddm{t}

\section{Helicity streams}
\label{sec:helstr}

The first new enhancement,
helicity streams, 
is an optimization specifically
targeting GPUs, which has already been
merged into a new 
release v1.01.01
of CUDACPP~\cite{bib:cudacpp364}.
Its 
interest
is the following.
On GPUs, 
an important performance indicator
is the dependency of throughput
on the GPU ``grid size''
(the total number of threads in the launch grid:
blocks-per-grid times threads-per-block),
which for CUDACPP 
corresponds
to the total number of events
processed in parallel 
in each 
GPU kernel launch cycle.
Two key performance metrics,
in particular, 
are the minimum grid size 
(i.e. the minimum number 
of events in flight)
necessary
to fill the GPU 
and reach the throughput plateau,
and the peak throughput
on this plateau.
In this context,
helicity streams represent
a major 
improvement,
as they not only increase peak throughput,
but they especially make it possible
to ramp up throughput to peak value
with two orders of magnitude fewer events,
notably
$\mathcal{O}$(100)
instead of 
$\mathcal{O}$(10k) 
for relatively complex 
physics processes
such as \ggttggg.
This is very 
important
in the traditional
\mgamc\ workflow,
which was designed to optimize
and execute event generation on CPUs
using iterations involving
$\mathcal{O}$(100-1k) events:
the initial release 
of CUDACPP,
conversely, 
required
much
larger numbers of events on GPUs,
resulting in less manageable
and more cumbersome user jobs.
This 
is also essential in the new
\mgamc\ workflow 
using
MadNIS~\cite{bib:madnis}
for phase space sampling,
because the gradient-descent training 
of neural networks requires relatively 
small batches of events used as training data,
generated on-the-fly.
In addition, 
while helicity streams
accelerate
the calculations
in CUDACPP LO libraries,
it was recently 
shown~\cite{bib:mvf}
that its benefits are
visible also when 
these libraries are
used to accelerate NLO 
MadGraph calculations on GPUs.

Technically,
this improvement is achieved
in helicity streams 
by combining the already existing 
event-level data parallelism,
which 
ensures efficient
lockstep processing on GPUs 
and SIMD CPUs,
with helicity-level task parallelism,
after swapping the order of the nested loops 
on events and helicities
in the ME calculation
on GPUs. 
In practice,
the main change 
in the code consisted
in splitting the
long monolithic
GPU kernel \sk,
which was looping
internally over 
all helicities
for each event,
into a host function
which internally
launches one GPU
kernel per helicity.
This makes it 
possible to process
helicities 
in parallel,
rather than
sequentially.
In addition,
the kernels
for different
helicities
were moved to
separate 
CUDA Streams.

It is important to point out that,
while this optimization 
may appear to be very 
specific to \mgamc,
both the underlying problem
(the need to fill a GPU
with massively parallel tasks)
and some elements of its solution
(the interchange 
of outer and inner nested loops)
are very 
general 
in GPU 
software, also in HEP.
A notable example is
the AdePT detector simulation software,
where
the massive parallelism required to fill GPUs
is only achieved by inverting 
the nested loops on Geant4 steps
and particles in each 
event~\cite{bib:severin}.
Nested loop interchange
is often essential 
also to exploit SIMD
in vectorized CPU software:
as described in detail
in the vCHEP2021 
proceedings~\cite{bib:vchep2021}
from our team, in particular,
the interchange of event and helicity loops 
to make the event loop the innermost loop
had already been implemented
in the CUDACPP vectorized C++ code 
from the very beginning,
as this was unavoidable 
to exploit
event-level 
data parallelism on SIMD CPUs.

An example of the
performance improvement
that can be 
achieved 
through the
helicity streams
optimization
on NVIDIA GPUs
is shown
in Fig.~\ref{fig:rd90dm}.
The plots refer to
the \ggttggg\ physics process,
one of the most complex
standard candles
that had regularly 
been used in previous 
CUDACPP developments.
The two figures
correspond 
to~ME calculations
in double 
and ``mixed'' 
precision;
the latter
is the 
CUDACPP mode where
Feynman diagrams
and QCD color sums
are computed 
in double and single
precision, 
respectively.
The various 
colored curves
represent
different software
versions and 
configurations,
some of which 
are only
described in the
next section.
The two sets of
curves
relevant to 
helicity streams
are the blue 
(``ihel0'')
and orange 
(``ihel1'') 
curves, which
correspond to
software performance
without and with
helicity streams,
respectively.
The blue curve,
in particular,
represents 
the latest CUDACPP
release v1.00.02
before the work
on kernel splitting
described in this paper.
Two effects are clearly
visible in the plot:
first, the curve
is significantly shifted
to the left,
indicating that 
peak throughput
is now reached
with only
${\cal O}$(100) events 
per grid in ihel1,
as opposed to 
${\cal O}$(10k) 
in ihel0;
in addition,
there is a moderate
10\% to 15\%
increase in 
peak throughput 
itself.

As for the majority
of the results presented
in this paper,
which were largely
developed in 2024-2025,
the throughput numbers
shown in Fig.~\ref{fig:rd90dm}
were obtained on
an NVIDIA V100 GPU,
a card based on a 
relatively old 
architecture from 2017.
The software described
in this paper was also
tested on an A100 GPU
(notably to obtain 
the results in  
Table~\ref{tab:ncu}),
based on a more recent
architecture from 2020,
and no significant
difference was observed
in the performance
patterns on the two cards.
In the context 
of the research presented
in this paper,
more recent GPUs than A100s
have not been tested;
while GPU architectures
keep evolving very rapidly,
however,
to the best of my knowledge
it is reasonable to assume
that the performance optimizations
described in this paper
are still relevant
also for such GPUs.

Helicity streams
are now used
by default
in CUDACPP.
This feature
was also
ported 
to AMD GPUs
using HIP Streams,
but no clear 
performance 
benefit
was 
observed
on AMD MI200 GPUs
(see Ref.~\cite{bib:arxivAV} 
for details);
this was not investigated 
further,
as performance optimization
for AMD GPUs was beyond
the scope of this work.
Since the
CUDACPP plugin
produces the
same code
for GPUs and CPUs
(with different
builds controlled
by {\tt \#ifdef} directives),
the software
refactoring
involved in
helicity streams
was also applied
to the C++
implementation
for SIMD CPUs,
where no 
performance change
was observed.

\tabncu{t}

\newcommand{\npar}{{\tt npar}}
\newcommand{\nevt}{{\tt nevt}}
\newcommand{\fptype}{{\tt fptype}}
\newcommand{\none}{{\tt none}}
\newcommand{\ssef}{{\tt sse4}}
\newcommand{\avxt}{{\tt avx2}}
\newcommand{\foty}{{\tt 512y}}
\newcommand{\fotz}{{\tt 512z}}

\section{BLAS color sums}
\label{sec:cublas}

The second new 
enhancement described 
in this paper, 
cuBLAS color sums,
is also an optimization specifically
targeting GPUs,
which has 
already been
merged into a new 
release v1.01.01
of CUDACPP.
The cuBLAS library
is NVIDIA's implementation
of BLAS (Basic
Linear Algebra Subprograms).
Initially,
the main
motivation for this work
had been 
an attempt to
exploit not only 
the CUDA cores of 
NVIDIA GPUs
but also their
Tensor Cores,
which 
on recent
hardware optimized
for the matrix algebra
operations used in AI
provide a large part 
of the computing power.
Developing code for
Tensor Cores, 
in fact, 
is challenging because
it requires the use of
programming APIs
other than CUDA:
an easier alternative
consists in using
specialized libraries
for AI or linear algebra
that internally use
the Tensor Core APIs,
cuBLAS being one of them.
Preliminary 
profiling
tests, 
whose results are
given in Table~\ref{tab:ncu},
seem to indicate that 
indeed Tensor Cores
are actively exploited
on A100 NVIDIA GPUs
for cuBLAS color sums
in double 
precision\footnote{
  Unlike the older V100 GPUs,
  A100 GPUs have dedicated
  FP64 Tensor Cores for
  double precision calculations.
  A more detailed 
  analysis of Tensor Core
  usage in cuBLAS color sums
  in different floating
  point precisions,
  or of the impact
  of 
  ``TF32 math mode''~\cite{bib:arxivAV},
  however,
  is beyond the scope 
  of this paper.
}.
However,
it eventually turned
out that 
using cuBLAS for
QCD color sums
is also very interesting
because,
with respect
to 
CUDA kernels,
it
significantly increases
ME throughput
in complex physics 
processes
in double precision
even on GPUs without 
FP64 Tensor Cores, 
such as the V100 
used in Fig.~\ref{fig:rd90dm}.
The 
implementation
using CUDA kernels
is in any case
the default,
while cuBLAS color sums
can be switched on
at runtime 
by setting
an environment variable.

\figcspctblas{t}

At a technical level,
the first step 
towards
cuBLAS color sums
consisted in
splitting
the kernel
calculating MEs
for each helicity
into two kernels,
one computing
the vector of
dual amplitudes 
$J=A+iB$ for
all 
color flows
from Feynman diagrams,
and another computing
the color sum
$J^HCJ$ using
the color matrix~$C$.
Since $C$ is real 
and symmetric,
this may be decomposed as 
\begin{equation}
(A^t-iB^t)C(A+iB)
= A^tCA + B^tCB,
\label{eq:jcj}
\end{equation}
i.e. as the sum
of two quadratic forms
$V^tCV$,
where the real 
vector $V$
is either
the real part $A$
or the imaginary part $B$
of the complex 
dual amplitude 
vector~$J$.

In my implementation
of cuBLAS color sums
I made two 
iterations.
My first attempt
simply
consisted in
replacing
the color sum kernel
for each helicity
by one host function
computing all relevant
cuBLAS multiplications
$CV$ and $V^t(CV)$
separately 
for each helicity.
The results
of this implementation,
represented by 
the red curves
(``ihel3'' and ``ihel3b'' 
with cuBLAS 
disabled and enabled) in 
Fig.~\ref{fig:rd90dm},
are very interesting.
To start with,
the default
CUDA kernel
implementation
(red-solid/ihel3)
achieves a 20\%
increase in
peak throughput
with respect
to the previous
version 
\mbox{(orange/ihel1)}:
this most likely
comes from
splitting the 
computation
into two kernels
per helicity
rather than 
a single one.
In addition,
the cuBLAS
implementation
(red-dashed/ihel3b)
has a slower rampup
than 
that using 
CUDA kernels,
but
achieves an even
higher peak throughput
for very
large GPU grids.
This seems to
indicate that cuBLAS
may perform very well,
but only 
on large data sets
(i.e. large
vectors and matrices).
This is what motivated
me to try a different
approach.

The basic idea
of my second 
implementation, 
in particular,
was to group together
the color sums 
for all helicities
as a single 
set of cuBLAS 
multiplications,
rather than perform 
a separate one
for each helicity.
This involved the
following changes.
First, I removed the
color sum dispatcher
that I had added to
the helicity loop,
and I implemented
instead a single
dispatcher for 
all helicities
rather than one 
per helicity.
In the default case where
color sum kernels are used,
the dispatcher now takes
care of launching separate
kernels for 
different 
helicities, in the
corresponding helicity streams;
if BLAS is selected 
at runtime,
however, the dual amplitudes
from 
different 
helicities
are concatenated 
to form a single much 
larger array of events,
as if the different 
helicities
for each event were treated
as different events,
and a single set
of cuBLAS 
multiplications 
is performed
in the default stream.
This is similar 
in spirit to batched 
BLAS~\cite{bib:dongarra}: 
many small multiplications 
are merged into fewer 
large ones, 
with strided batched 
general matrix-matrix
multiplication 
(GEMM)~\cite{bib:shi}
used for the 
final dot products.
As shown in Fig.~\ref{fig:rd90dm},
the results
of this new cuBLAS
implementation
(black-dashed/``ihel3p1b'')
in double precision
are very good: 
peak throughput
is 20\% higher
than in the 
new CUDA kernel
implementation
(black-solid/``ihel3p1''),
and around 65\% 
higher than in
the original
CUDACPP software
(blue/ihel0).

The new 
CUDA kernel
implementation
ihel3p1 
is now the default
in CUDACPP v1.01.01.
This
is also 5\% higher
than the previous
kernel implementation
ihel3,
thanks to an additional
minor optimization
which had been added
long ago to C++ code
but not yet to CUDA:
in particular,
the color sum kernel 
is now rewritten 
using 
a triangular matrix, 
to ensure that the 
non-diagonal
terms of the symmetric 
color matrix are only used 
once in the
calculation with 
a factor 2, 
rather than twice.

When using 
mixed precision,
the interest of
cuBLAS seems much lower,
as its performance
is comparable to,
or 
slightly lower than,
that of the CUDA kernel
implementation of 
color sums.
What is striking, 
however,
is that the
peak throughput
achievable with cuBLAS
in double precision
is now almost the same
as that achievable
with kernels or cuBLAS
in mixed precision,
a mode which had 
been introduced~\cite{bib:acat2022}
specifically to achieve
higher throughputs:
this may be relevant
where double precision
is required
for numerical stability,
e.g. when using CUDACPP
in NLO calculations~\cite{bib:mvf}.
One should remember,
in any case, that
hardware support 
for double precision (FP64) 
calculations has been decreasing
in recent GPU architectures 
optimized for AI,
and it is therefore still
very important to 
investigate the use
of lower precision modes
for matrix element calculations;
some developments
in this direction
have recently been implemented
in MadGraph7~\cite{bib:mg7}.

A complementary
view of color sum
implementation
performances
is given in 
Fig.~\ref{fig:cspctblas},
which shows
the fraction of 
the ME computation time
that is spent 
in the color sum,
as a function 
of the number 
of events {\tt nevt}
processed in parallel
in one GPU iteration.
The plots show that
the latest cuBLAS
implementation
ihel3p1b
reduces the weight 
of color sums
to between 5\%
and 10\%,
both in double
and mixed precision.
For comparison,
this was 30\% 
in double precision
using the 
previous kernel
implementation
ihel3,
a figure that
is probably 
comparable
to that 
of the original CUDACPP
before 
any kernel splitting
optimizations.

As in the case
of helicity streams,
the new 
color sums have
also been ported
to AMD GPUs
using hipBLAS,
but a very poor 
performance 
was observed~\cite{bib:arxivAV}
on AMD MI200 GPUs;
this was not investigated 
further because,
as previously mentioned,
performance optimization
for AMD GPUs was beyond
the scope of this work.
The 
code refactoring
implied by
BLAS color sums
was also applied
to their C++
implementation
for SIMD CPUs,
with no notable
effect in performance.
As described in
Ref.~\cite{bib:arxivAV},
a few additional
studies and 
optimizations
specific to the 
vectorized C++ 
implementation
of color sums
were also performed,
although these
have not been
integrated 
upstream.
One of the main outcomes
of these studies,
in particular,
has been 
to clarify
that in the ``\none'' C++ 
build, where by 
construction no 
event-level
vectorization
takes place
and which was
meant to provide
a SIMD-free
reference for
comparison to the 
other SIMD build modes,
auto-vectorization
by the compiler
is --- by mistake --- 
still allowed,
and this ends up
exploiting 
color-level 
SIMD parallelism
in QCD color sums.
While this is not
a functional problem,
this defeats the 
purpose of \none\ builds,
because it increases
their throughput 
and makes it more
difficult to interpret
the speedups
achieved by other SIMD modes
in CUDACPP
through event-level
data parallelism.

Finally, 
it is worth noting 
that the performance
of the new 
ihel3p1/ihel3p1b
color sum
implementations 
on GPUs,
both via CUDA kernels
and via cuBLAS,
is very good 
despite the fact
that ME computations
now involve the 
storage and retrieval
into/from 
GPU global memory
of 
dual amplitudes,
which in ihel0
and ihel1 
were previously
accessed inside 
a single kernel
using GPU 
registers.
GPU global memory access,
in fact, 
implies
a large cost overhead,
which may significantly
affect the overall
performance of a 
calculation.
This is especially clear,
for instance,
in the Feynman diagram
splitting studies
described 
in the next section.

\figdpgscan{t}

\section{Feynman diagram splitting}
\label{sec:fdsplit}

The third new
enhancement described
in this paper,
Feynman diagram splitting,
is a development
that benefits both
CPUs and GPUs,
even if it 
originally
targeted
only the latter.
Unlike helicity streams
and cuBLAS 
color sums,
it has not yet 
been integrated
upstream
in the CUDACPP 
repository.
This new development
essentially consists
in decomposing 
into many shorter units
the large 
GPU kernel
or CPU function
that computes
dual amplitudes
from all Feynman diagrams.

Initially, 
the main motivation 
for exploring this technique
had been to investigate
whether
splitting
this 
kernel into
many shorter ones,
each computing 
a limited number of 
diagrams,
could lead to 
higher throughputs
on GPUs 
thanks to lower
``register pressure'',
i.e. to a decrease
in the number of GPU registers
used by each kernel.
However,
it soon became clear 
that this strategy 
reduces throughput 
instead of increasing it:
this is mainly 
because the 
intermediate results 
that must be passed
across the calculations
of different 
Feynman diagrams,
notably
the wavefunctions
of external and internal
particles,
must be stored into
GPU global memory
at the end 
of one kernel
and retrieved from it
at the start 
of the next kernel,
and this massively 
slows down 
the calculation.
This is an example
of the classic
kernel fusion trade-off 
between large and small kernels
on GPUs,
where both extremes
lead to performance issues:
``megakernels''~\cite{bib:megakernel}
lead to high register pressure,
but small kernels lead 
to high global memory 
usage~\cite{bib:kernelfusion}
as well as kernel launch overhead.

There is, however, also 
a second motivation for
Feynman diagram splitting,
and this 
benefits
both GPUs and CPUs.
For very complex physics
processes, such as QCD
processes with large numbers 
of final state gluons,
the number of
diagrams
is so large 
that it becomes impossible
to compute them all 
in a single function,
as build-time or run-time
errors due to CPU or GPU 
resource exhaustion 
start to appear.
In this context,
Feynman diagram
splitting 
techniques
achieve some
useful progress,
as they make it possible
to calculate MEs
for the \twotosix\ process 
\ggttgggg\ on CPUs and GPUs
and for the \twotoseven\ process 
\ggttggggg\ on CPUs.
These processes, which
involve over 15k
and over 230k Feynman
diagrams, respectively,
were previously
non-computable 
using the \mgamc\ CUDACPP 
software. 

In this context,
it should be noted 
that splitting a calculation 
into smaller components
to work around hardware
and software constraints
is not a new technique.
In particular,
the very first activities
on porting MadGraph to GPU
in the years 
2010s~\cite{bib:heget1,bib:heget2},
which unfortunately 
never made it
into a production release
of the software,
reported that the
hardware and software
available at the time
made it impossible
to build and execute
a calculation involving
more than 40k diagrams,
even after splitting it
into many smaller pieces.
More recently,
a somewhat similar 
situation has been described
in the successful port 
of MadGraph calculations 
to AMD Versal devices,
which combine FPGA fabric 
with arrays of AI Engine 
vector processors~\cite{bib:fpga},
where the very tight
limits on hardware memory 
required the partitioning
of the generated code
into an eight-stage cascade.

In more detail,
in my work on Feynman 
diagram splitting
I tried different
strategies 
over time.
The first attempt
(``ihel4'' in 
Ref.~\cite{bib:arxivAV})
consisted in defining
one GPU kernel
for each Feynman diagram.
This 
resulted in
very 
poor performance
in \ggttggg,
mainly because
of the cost of
GPU global memory access,
but possibly also
because of the overhead
involved in launching
many CUDA kernels.
To address the latter
and evaluate its
impact,
I implemented
kernel launch
orchestration
using CUDA Graphs:
the complete
kernel launch
sequence is recorded
on the first execution,
and it 
is later
used for launching them
again much faster
in the same order
on the next executions.
This does result
in a minor increase
in throughput,
as long as each kernel
is executed repeatedly
and not just once,
but the slowdown
caused by GPU global memory
access remains 
the dominant effect.
Overall, 
many GPU kernels
with a single 
Feynman
diagram in each of them
perform much worse
in \ggttggg\ 
than a single kernel
processing all diagrams,
even if CUDA Graphs
are enabled.

\tabggttfourggpu{t}

\newcommand{\dpg}{\texttt{dpg}}
\newcommand{\dpf}{\texttt{dpf}}
I therefore 
moved to
an intermediate 
strategy, where 
code generation
can be configured
to partition all
Feynman diagrams
into several groups,
with a user-defined
parameter \dpg\ defining
the maximum number 
of diagrams
per group:
each group has exactly 
\dpg\ diagrams,
except at most 
for the last
group which can 
have fewer diagrams.
Another user-defined
parameter \dpf\ controls
the minimum number 
of diagrams
per source code file:
for instance,
\dpf=100 with 
\dpg=20 results
in 5~groups
of 20~diagrams each
per file.
The order in which
Feynman diagrams
are processed
is in any case 
always the same,
because 
for each
diagram the code
generation algorithm
knows which 
wavefunctions have 
already been computed,
and which ones 
must still be computed.
The software
can then be built
in one of two modes.
In the first mode 
({\tt DCDIAG=0}
or ``ihel5''~\cite{bib:arxivAV}),
a separate GPU kernel 
per diagram group
is launched 
in each helicity stream.
As shown
in the left plot of 
Fig.~\ref{fig:dpgscan},
the throughput 
of this strategy
with one 
kernel processing
all diagrams
as a single group
is essentially 
the same as that
previously seen 
in Fig.~\ref{fig:rd90dm}
(around 16500 MEs/s
with 1000 threads
for \ggttggg\ in 
mixed precision),
but performance
gets worse as
the number of diagrams
per group decreases
and the number 
of kernels increases,
due to the
increasing 
overhead
from GPU global 
memory access.
In the second mode 
({\tt DCDIAG=1}
or ``ihel6''~\cite{bib:arxivAV}),
a single GPU kernel
for all Feynman diagrams 
is launched
in each helicity stream,
which internally
calls many
GPU device 
functions
corresponding
to different
diagram groups.
With respect
to launching
a separate kernel
for each Feynman
diagram group,
this strategy
has a much better
performance
because the 
intermediate
wavefunctions
exchanged between
different diagram groups
are now accessed
in GPU registers
(within one kernel)
rather than in
GPU global memory
(at the interface
between kernels).
For technical reasons
related to the
handling of coupling
constants and other 
physics parameters,
however,
GPU relocatable device code
(i.e. the CUDA 
{\tt rdc} option)
is needed 
in this strategy,
which may degrade
performance
in some cases.
As shown
in the right plot
of Fig.~\ref{fig:dpgscan},
in particular,
there seems to be
a sweet spot
in performance
for the {\tt DCDIAG=1} 
implementation
when diagram groups
are neither too large
nor too small:
for \dpg\ values
between 100 and 1000,
throughputs
are comparable to,
or only slightly 
lower than,
those of 
Fig.~\ref{fig:rd90dm}.
In other words,
Feynman diagram
splitting with
{\tt DCDIAG=1}
can be configured
to significantly 
improve
manageability,
leading to
a small number
of shorter 
source code files,
at the cost
of only a limited loss
in performance.
This is 
especially interesting
for more complex
physics processes that,
unlike \ggttggg,
cannot presently 
be computed in CUDACPP
without Feynman
diagram splitting.

\tabggttfourgcpu{p}

\tabggttfiveg{t}

One such example
is the \ggttgggg\ process,
which involves 
over 15k Feynman diagrams.
In the past,
some tests of 
this process
had already
been attempted
using the previous 
ihel0 software 
with a monolithic
\sk\ 
kernel,
but they had immediately 
appeared very 
challenging.
One CUDA build
that I had launched
in 2023
had gone on for more 
than one week before 
I eventually stopped it.
Similar problems had
also affected 
the C++ code:
the build 
using the 
{\tt gcc} compiler
had crashed
with an internal error,
while the {\tt clang}
build had succeeded
but had taken 32 hours.
Diagram splitting
dramatically improves
this situation,
both for the GPU
and C++
implementations.
As shown 
in Table~\ref{tab:ggtt4ggpu},
it is 
now possible to build
and execute 
\ggttgggg\ on GPUs,
as long as the number 
of diagrams per group
is not too large.
In particular,
the {\tt DCDIAG=1}
mode 
achieves 
much higher
throughputs
than {\tt DCDIAG=0}
as there is no overhead
from global memory 
access for wavefunctions, 
but fails
at runtime
for \dpg=200,
and does not
even build
for \dpg=1000.
Overall,
the best results
are obtained
with {\tt DCDIAG=1}
for \dpg=100,
where the code
builds and runs,
with better 
throughput than
at lower \dpg\ values.
On CPUs,
there is no distinction
between {\tt DCDIAG=0}
and {\tt DCDIAG=1} modes,
since no GPU kernels
or device functions
are involved:
Feynman diagram groups
are just 
different functions,
possibly in 
different files,
which are called
in a given order.
As shown 
in Table~\ref{tab:ggtt4gcpu},
the \ggttgggg\ process
can now be built 
and executed
also on CPUs,
except if a single
diagram group is used,
in which case the
{\tt gcc} build fails.
The best
runtime performance,
including excellent
SIMD speedups,
is achieved
when there are 
only two Feynman
diagram groups
in two files,
i.e. for \dpg=10000.
Throughput 
decreases by 
at most about
5\% for \dpg=1000,
where code builds
on the other hand 
are almost one order
of magnitude
faster;
for groups with even
fewer diagrams,
however,
runtime performance
and 
SIMD speedups
start to degrade
more significantly.

I then tested
Feynman diagram splitting
also in the \ggttggggg\ process,
which involves 
over 230k Feynman diagrams.
Since code generation 
for this process takes 30h,
I only attempted one
configuration,
using 1000 diagrams per group.
It turns out that,
both for the C++ 
and CUDA builds,
the main challenge 
in this case 
does not come
from Feynman diagrams
but from the size 
of the \mbox{5k x 5k} 
color matrix,
which significantly
complicates software builds.
In the case of CUDA,
I tried several strategies
to address various 
build errors,
but none of them succeeded:
in particular,
linking fails with the 
{\tt relocation truncated to fit}
error, which signals
that the executable
would be too large 
for the linker to handle.
In the case of C++,
I was instead able 
to build and execute
the software
after some ad-hoc 
changes in compiler flags.
The results of runtime
performance, which are shown 
in Table~\ref{tab:ggtt5g},
show that the SIMD speedup
is excellent in the color sum
but quite poor 
in the Feynman diagram
calculation.
This seems to suggest 
that CPU memory access 
in Feynman diagram
calculations
may be the limiting factor
of this computational 
workflow: one possible
explanation, which
may deserve further
profiling tests,
is that the 5834
wavefunctions processed
in this calculation
are too large for
the processor's L2 cache,
also keeping in mind that
the working set grows 
with the SIMD vector width.
To my knowledge,
this is in any case
the first successful
execution of such 
a complex \twotoseven\ process
using CUDACPP in \mgamc.

It should be noted that,
unlike helicity streams
and BLAS color sums,
Feynman diagram splitting
has not been integrated
upstream in the CUDACPP
code repository.
While this technique
makes it possible 
to achieve 
the calculation 
of processes 
with a large number of
final state gluons,
in fact, 
priority 
has been given to
another
recent development,
AmpliCol~\cite{bib:amplicol1,bib:amplicol2},
which implements
a different approach
to handle large 
multiplicity processes,
based on 
Berends-Giele recursion 
relations~\cite{bib:bg}
and was recently
integrated in the
new MadGraph7 
framework~\cite{bib:mg7}
via its
pyAmpliCol~\cite{bib:pyac}
extension.
Compared to Feynman
diagram splitting
in CUDACPP,
which is a
strategy
to compute 
a complete
traditional ME workflow
as fast as possible,
recursion relations,
a technique
which has already been
successfully ported
to GPUs by different 
generator teams~\cite{bib:bg-bothmann,bib:pepper,bib:martinez},
focus instead on reducing
the amount of calculations
to execute,
making it possible
to achieve much higher
throughputs for
complex physics processes.
I still find it interesting, 
in any case, 
to investigate
how far one can push
brute-force
calculations based 
on computing
all Feynman diagrams,
to identify some
practical bottlenecks
in the software 
and hardware we use,
but also because
these calculations 
may provide a complementary
tool to cross-check 
other approaches.
A detailed cross-check
of the results shown here
against other approaches,
however, is beyond the
scope of this paper.

\section{Conclusions}
\label{sec:concl}

In this paper,
I have summarized
my work on three
enhancements
of the CUDACPP plugin 
for the MadGraph5\_aMC@NLO 
(\mgamc) generator
on GPUs and vector CPUs.
This work has mainly 
targeted the CUDA
implementation 
for NVIDIA GPUs,
but 
also benefits
the vectorized C++ 
implementation for CPUs. 
The new approach mainly
consists in splitting
the calculation 
of matrix elements (ME),
which had been so far performed
using a single large GPU kernel,
into smaller kernels.
The first and 
most important optimization,
helicity streams,
reduces by two orders
of magnitude 
the minimum number of events
that must be processed 
on a GPU to use it efficiently:
this is very important
in the traditional
\mgamc\ workflow,
which was designed 
for event generation on CPUs
using iterations involving
only relatively few events,
and will also be 
essential in the new
workflow based on 
MadNIS phase space sampling.
The second enhancement,
which consists in the
implementation
of QCD color sums 
using cuBLAS,
significantly 
accelerates
this part of the calculation 
for complex physics processes
and allows 
in some cases
the exploitation 
of NVIDIA GPU Tensor Cores.
The third enhancement,
Feynman diagram splitting,
enables the calculation
of complex physics processes
that were previously 
incomputable with CUDACPP,
such as \ggttgggg\ on GPUs
and \ggttggggg\ on CPUs,
which involve over 15k
and 230k Feynman
diagrams, respectively.
Helicity streams
and cuBLAS color sums
have already been
integrated in new 
CUDACPP and 
MadGraph releases\footnote{
  The research described
  in this paper and in
  Ref.~\cite{bib:arxivAV} 
  was largely achieved
  in 2024-2025 and 
  exclusively focused
  on the CUDACPP plugin
  of MadGraph5\_aMC@NLO.
  Since that time,
  the CUDACPP software
  has been integrated
  into the new MadGraph7
  framework~\cite{bib:mg7} ---
  released in December 2026 ---
  as an in-house 
  ``MadMatrix'' component,
  which is no longer 
  an optional external plugin
  but is instead hosted in the
  same repository and
  is now the default
  matrix element engine
  for LO calculations.
  MadMatrix also contains
  many additional optimizations
  that were absent in CUDACPP
  (to name just a few,
  flavour grouping,
  additional reduced 
  floating-point 
  precision modes
  and helicity recycling),
  as described
  in detail in Ref.~\cite{bib:mg7}.
  While many details 
  have changed, 
  the main optimizations
  described in this paper 
  are still used by default 
  in MadMatrix: the removal 
  of the helicity loop 
  from the GPU kernel, 
  so that different helicities 
  may be processed in parallel,
  and the separation 
  of the Feynman diagram 
  and color sum kernels.
  Conversely,
  separate CUDA Streams
  for different helicities
  are no longer 
  used by default
  in MadMatrix,
  and cuBLAS color sums
  are not supported 
  in its default 
  asynchronous mode, 
  but both features
  are still available
  in the code,
  although not reachable 
  through its default interface.
  A more complete
  analysis of the 
  differences between
  CUDACPP and MadMatrix
  is, however, beyond 
  the scope of this paper.  
}.
Feynman diagram splitting,
conversely, represents
a fully functional prototype,
but priority was 
given to other developments
like AmpliCol that 
offer different ways
to handle large 
multiplicity processes,
based on recursion relations.
Additional details
about this work
are available 
in~Ref.~\cite{bib:arxivAV},
from which this 
article was derived.

\section*{Acknowledgements}

I thank the 
MadGraph5\_aMC@NLO team
for our collaboration
on many aspects of this project.
In particular,
I thank
Olivier Mattelaer for our initial
discussions and 
coding together
for the new developments 
shown in this paper
during the Lugano GPU Hackathon
in September 
2022~\cite{bib:hack2022},
and more generally for our
effective
collaboration 
over many years on 
the MadGraph on GPU 
developments.
I thank
Daniele Massaro
for useful discussions 
about SIMD support in CUDACPP
and for his help in the
integration of this work
in new production releases
of the CUDACPP software.
I thank
Rikkert Frederix and Timea Vitos
for enlightening discussions about AmpliCol,
and 
Theo Heimel for useful clarifications on MadNIS.
I kindly 
acknowledge the use 
of LUMI HPC resources 
under project 
465001592 
(CERN / MadGraph GPU porting,
EHPC-DEV-2024D11-007)
to test this work on AMD GPUs.

The research described 
in this paper was 
largely achieved in 2024-2025,
before the rise of
LLM-assisted code development;
to be specific,
I personally developed
the software optimizations
described in this paper
without the help of any
LLM coding agent.
My use of AI in this research
was limited to querying
the syntax of cuBLAS API calls
with ChatGPT~\cite{bib:chatgpt},
and reviewing the text
I wrote for this paper
with Claude~\cite{bib:claude}.
This is very different
from the approach I have
followed in my recent
MadVfold project~\cite{bib:mvf},
which is based on a test-centric
LLM-assisted software
development process.

\newcommand{\arxiv}[1]{\href{https://arxiv.org/abs/#1}{arxiv:#1}}
\newcommand{\doi}[1]{\href{https://doi.org/#1}{doi:#1}}
\newcommand{\doiref}[2]{\href{https://doi.org/#2}{#1}}
\newcommand{\Href}[2]{\href{#2}{#1}}
\renewcommand{\url}[1]{\href{#1}{#1}}

\end{document}